\documentclass{article}
\usepackage{microtype}
\usepackage{graphicx}
\usepackage{amsmath,amssymb}
\usepackage{hyperref}

\usepackage[preprint]{icml2026}
\usepackage{xurl}

\hypersetup{hidelinks,pdftitle={MAGOS: An Autonomous Megakernel Agent for Jointly Optimizing Task Graphs, Operators, and Schedules}}
\newcommand{\sys}{\textsc{MAGOS}}
\newcommand{\us}{\,\mu\mathrm{s}}

\newcommand{\para}[1]{\smallskip\noindent\textbf{#1}}

\icmltitlerunning{MAGOS}

\begin{document}

\twocolumn[
\icmltitle{MAGOS: An Autonomous Megakernel Agent for Jointly Optimizing\\
Task Graphs, Operators, and Schedules}

\icmlsetsymbol{corresponding}{*}
\begin{icmlauthorlist}
\icmlauthor{Xingbo Gao}{zju}
\icmlauthor{Lingxiao Ma}{pku}
\icmlauthor{Yunchao Jiang}{agibot}
\icmlauthor{Ruxia Zhang}{agibot}
\icmlauthor{Xiao Ma}{agibot}
\icmlauthor{Tong Meng}{agibot}
\icmlauthor{Yang Yang}{agibot,corresponding}
\icmlauthor{Yuling Zhou}{agibot}
\icmlauthor{Ruiyang Zhou}{agibot}
\icmlauthor{Honglin Wang}{agibot}
\icmlauthor{Jiawei Li}{agibot}
\icmlauthor{Maoqing Yao}{agibot}
\end{icmlauthorlist}
\icmlaffiliation{zju}{Zhejiang University, Hangzhou, China}
\icmlaffiliation{pku}{Peking University, Beijing, China}
\icmlaffiliation{agibot}{AgiBot, Shanghai, China}
\icmlcorrespondingauthor{Yang Yang}{gabriel@agibot.com}

\printAffiliationsAndCorrespondence

\icmlkeywords{Machine Learning, Systems, GPU Kernels, LLM Inference, Autonomous Agents}

\vskip 0.2in
]

\printAffiliationsAndNotice{}

\begin{abstract}
A megakernel executes a computation in one persistent GPU kernel,
eliminating gaps between kernel launches. Changing a task boundary or
the time at which an operator publishes an output can leave workers idle
under a previously effective schedule, reducing bandwidth utilization.
We present \sys{}, an autonomous agent that starts from a conventional
implementation and jointly optimizes the task graph, operator
implementations, and worker schedule. Its optimization harness combines
an editable megakernel template with tools to estimate multiprocessor idle
time and locate stalls within tasks using warp-level traces. The agent
uses these diagnostics to guide edits, checks outputs against a reference,
and times execution on the GPU. For schedule edits, the harness varies
task costs and benchmarks queues with the same compiled operators.
Across 60 configurations on three GPU architectures, \sys{} achieves
$1.02\times$--$1.45\times$ decode-step speedups over the faster of tuned
vLLM and SGLang, with absolute gains in memory bandwidth utilization of
1.9\%--23.6\%.
\par\smallskip\noindent
\textbf{Code:} \href{https://github.com/AgibotTech/MAGOS}{\nolinkurl{github.com/AgibotTech/MAGOS}}
\end{abstract}

\section{Introduction}
\label{sec:intro}
The cost of generating a token depends in large part on what the
accelerator must read to produce it. At small batch sizes and short
sequence lengths, loading the model weights can dominate a decode
step~\citep{pope}. As the context grows, attention must also read a
longer key--value (KV) cache. FlashAttention uses tiling to reduce
transfers to and from GPU DRAM~\citep{flashattention}. For a single
query token, Flash-Decoding divides the KV cache among GPU workers and
combines their partial results~\citep{flashdecode}. Parallelism also
exists across operators when a consumer can use the first part of an
activation while its producer computes the rest.

Task-level execution makes this overlap possible. Rammer expresses work
within and across operators as schedulable tasks~\citep{rammer}.
For language model decoding, \citet{hazy} used this granularity to
overlap successive projections in a persistent GPU kernel. In their
Llama-1B feed-forward layer, they divided the intermediate activation into four
chunks, each with a separate readiness counter. A down-projection task
could then start as soon as its own input chunk was ready. Mirage Persistent Kernel (MPK)
automates the construction of such kernels by lowering tensor programs
to task graphs at streaming multiprocessor (SM) granularity and
generating code for the tasks~\citep{mpk}. Once such a kernel runs,
how should an optimizer decide what to change when its workers still
spend time waiting?

Coding agents provide a way to investigate this question.
KernelBench found that execution and profiling feedback can improve the
kernels generated through iterative refinement~\citep{kernelbench}.
For whole-model decoding, AutoMegaKernel checks the safety of
agent-proposed schedules before launch~\citep{amk}, and ForgeMegakernel
guides an agent through successive construction milestones while
checking intermediate results~\citep{forge}. Argus shows that an
optimization agent can also benefit from hardware measurements
attributed to specific regions of a running megakernel~\citep{argus}.
For the down projection, identifying the waiting region is the starting
point. Choosing an edit requires tracing the wait to the event that
delayed the consumer.

Consider three reasons for a down-projection task to wait. A dependency
on the full activation can prevent it from using an already available
chunk, motivating the finer task boundaries in \citet{hazy}. With
chunk-level dependencies in place, a long gap between writing a chunk
and signaling its counter points to the producer's implementation.
The producer can also signal promptly once it runs and still start
late because unrelated work precedes it in its queue. In that case the
optimizer can test an earlier queue position.
Moreover, splitting a task changes the work assigned to each queue,
and signaling an output earlier changes when another worker can use it.
A schedule chosen before either edit may therefore leave the newly
exposed parallelism unused.

We present \sys{}, an autonomous agent that uses these distinctions to
jointly optimize the task graph, operator implementations, and worker
schedules of a megakernel. Its optimization harness connects the tasks
in an editable template to their operator code, queue positions, and
trace events. The agent can follow a
wait from the consumer to its producer, compare their warp-level
timestamps, and test an edit to the implicated component. After a graph
or operator edit, it can search for a schedule that takes advantage of
the new task boundaries or readiness times. Correctness checks and GPU
measurements of the full decode step determine which candidates it
retains.

Our contributions are as follows.
\begin{itemize}
\item We introduce \sys{}, an autonomous agent that jointly optimizes
the task graph, operator implementations, and worker schedule of a
megakernel. It uses execution profiles to decide which component to edit
and revisits scheduling decisions as edits change when tasks become ready.
\item We develop a megakernel optimization harness that links an editable
template to SM idle-time estimates and warp-level traces through shared
task identifiers. The agent can trace a waiting task to its producer and
use cost-model search to test alternative queue placements with one
compiled binary.
\item We evaluate \sys{} against tuned vLLM and SGLang across three GPU
architectures. It achieves lower GPU decode-step latency in all 60
configurations, with speedups of $1.02\times$ to $1.45\times$ over the
faster baseline at each operating point.
\end{itemize}

\section{Related Work}
\label{sec:related}

\para{Kernel agent.} KernelBench tests whether generated GPU kernels
produce correct outputs and outperform a reference~\citep{kernelbench}.
K-Search separates algorithmic planning from code generation~\citep{ksearch}.
AdaExplore uses recurring failures to guide subsequent trials~\citep{adaexplore}.
In CAKE, an agent specifies warp roles, data movement, and synchronization
in a representation the compiler can check~\citep{cake}. For whole-model
decoding, ForgeMegakernel validates intermediate stages of
construction~\citep{forge}, and AutoMegaKernel checks proposed schedules
for unsafe dependencies before launch~\citep{amk}. \sys{} traces a
consumer's stall back to its producer to decide whether to split a task,
change how it publishes an output, or move it earlier in the queue. It can
revisit placement after an edit changes when data become ready.

\para{Megakernel implementation.} TASO generates verified graph
substitutions~\citep{taso}. Mirage combines algebraic rewrites with
code transformations at kernel, thread-block, and thread
granularity~\citep{mirage}. A megakernel must also coordinate its
tasks. Rammer schedules tasks across operators~\citep{rammer}, and
\citet{hazy} use per-SM queues and counters to start a consumer when
its input tile is ready. MPK generates task graphs and CUDA code from
tensor programs~\citep{mpk}. Ada-MK searches offline for an execution
order given a deployment configuration~\citep{adamk}. Event Tensor
expresses tile dependencies for dynamic shapes and data-dependent
workloads~\citep{eventtensor}. A ready producer can still wait behind
unrelated tasks. Argus attributes measurements to program
regions~\citep{argus}. \sys{} links queue positions to warp traces to
locate that producer and test a change to its placement or code.

\section{MAGOS}
\label{sec:agent}

\begin{figure*}[t]
\centering
\includegraphics[width=\textwidth]{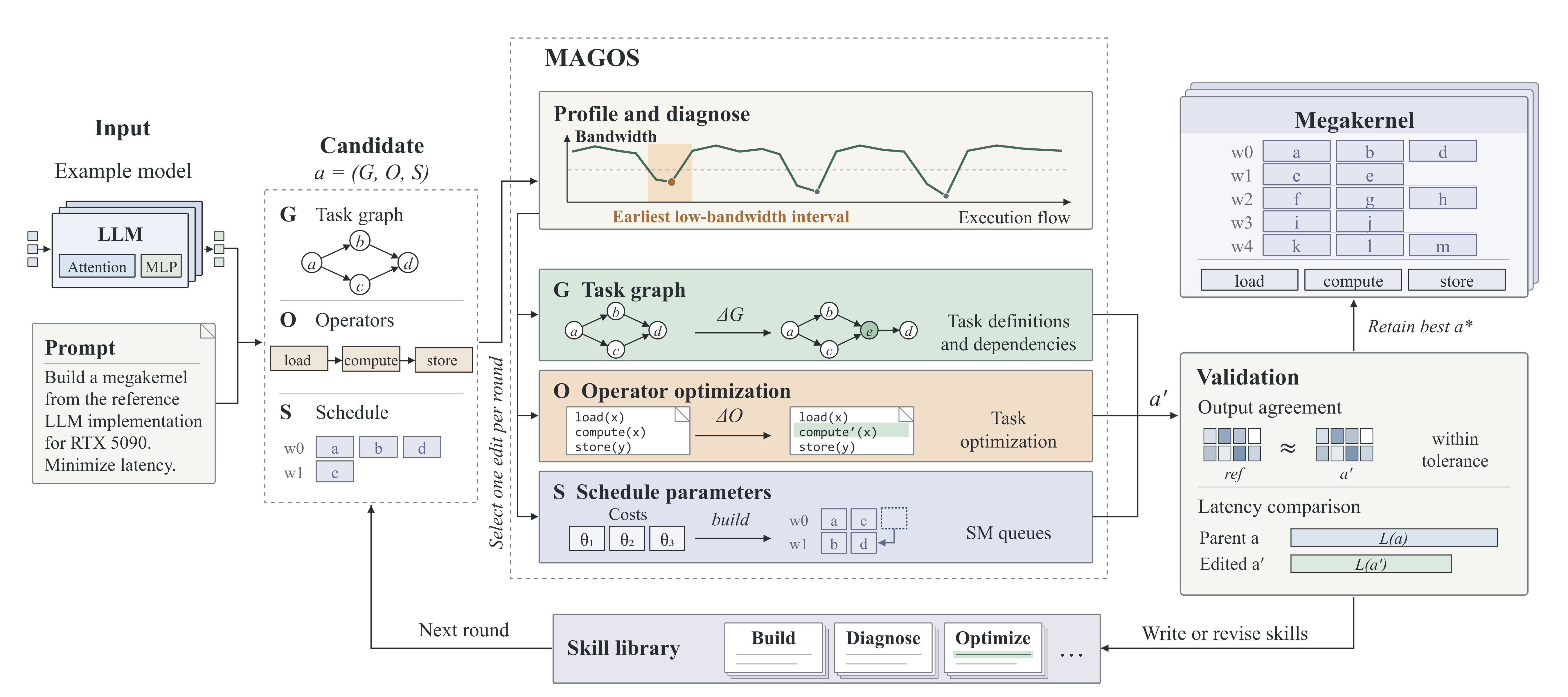}
\caption{The \sys{} optimization loop. Starting from a working candidate,
the agent diagnoses a stall, edits the task graph ($G$), operator code
($O$), or schedule ($S$), and checks the result against the reference.
GPU timings and the record of prior edits guide the next round.}
\label{fig:overview}
\end{figure*}

Given a reference implementation, a target GPU, and a set of operating
points, \sys{} searches for a megakernel that reproduces the reference
outputs and minimizes latency. At each round, the agent uses evidence
from a running candidate to decide whether to change the task graph,
an operator implementation, or the schedule (Figure~\ref{fig:overview}).

\subsection{Editable Components}
\label{sec:agent-edits}

\begin{figure*}[t]
\centering
\includegraphics[width=\textwidth]{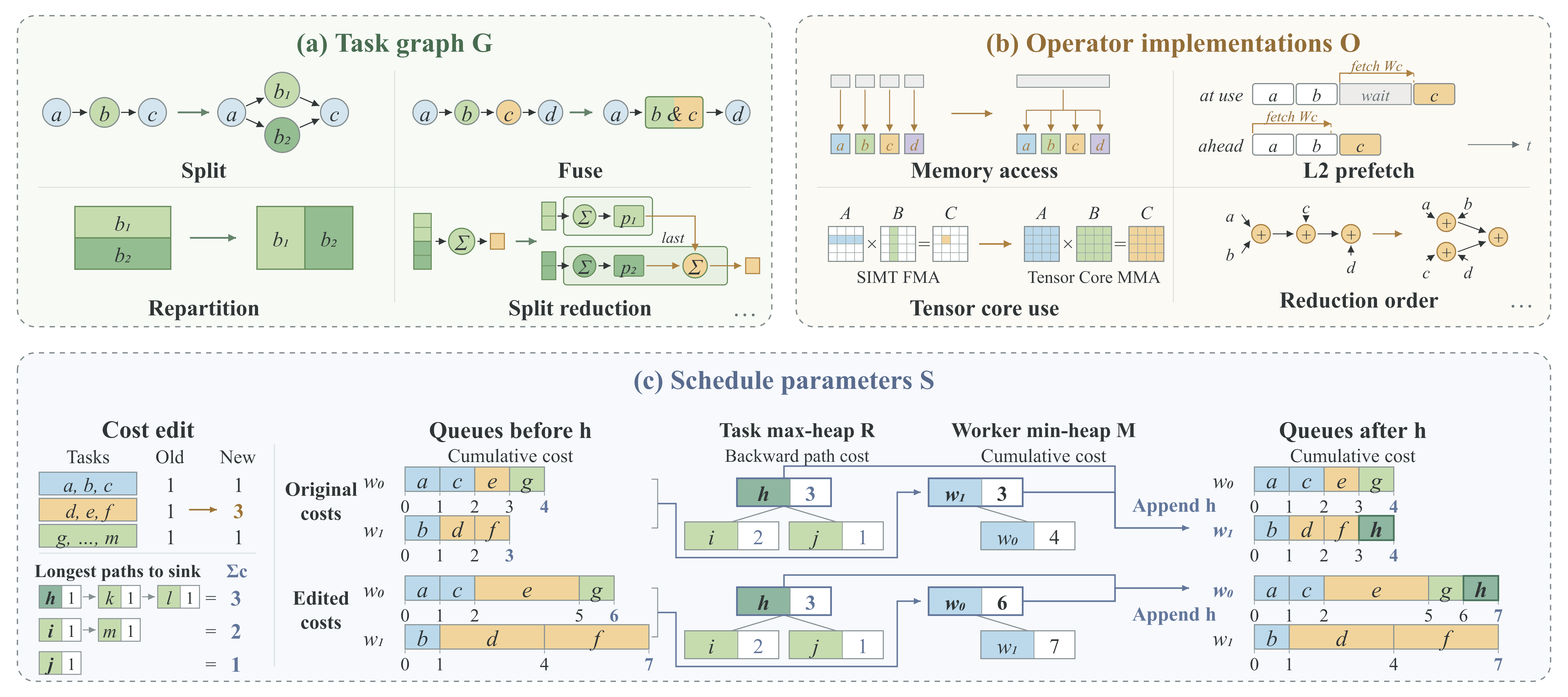}
\caption{The agent's three kinds of edits. (a) A graph edit changes the
task partition or its dependencies. (b) An operator edit changes how a
worker executes a task. (c) A schedule edit changes task placement. In
this example, increasing the costs of $d,e,f$ moves $h$ from worker
$w_1$ to $w_0$.}
\label{fig:edits}
\end{figure*}

A candidate $a=(G,O,S)$ describes which tasks exist, how each task
executes, and where and in what order the tasks run. A round targets one
of these decisions. The changes needed to make the result executable
depend on which decision the agent revises (Figure~\ref{fig:edits}).

\para{Task graph ($G$).} A node is a unit of work, such as a projection
tile, and an edge connects a producer to a task that reads its output.
The agent can split a reduction, fuse tasks, or change a tile shape.
For example, a Down projection can start work on one input chunk as soon
as the corresponding UpGate task publishes it. Exposing that dependency
requires both a new task boundary and a handler that computes a partial
sum. After a graph edit, the agent adapts the affected handlers,
regenerates task identifiers and byte counts, and measures the new graph
with round-robin queues by default. This gives subsequent scheduling
trials a baseline on the same graph.

\para{Operator implementations ($O$).} An operator edit changes how a
worker executes an existing task. The agent can change how warps load
weights, how they use shared memory, or in what order they reduce partial
results. If the task boundaries and dependencies are preserved, the agent
can run the new binary with the parent's queues to measure the effect of
the code change. It can then reschedule the graph to account for changes
in how long tasks take.

\para{Schedule ($S$).} A schedule assigns each task to a worker and a
position in its queue. A producer with ready inputs may sit behind
unrelated work in its queue, delaying several consumers. The agent can move
that producer earlier, assign it to another worker, or search over the
costs that determine queue placement (\S\ref{sec:tools-search}). Each
candidate schedule runs with the same graph and compiled operators.

\subsection{Optimization Loop}
\label{sec:agent-loop}

In each round of Algorithm~\ref{alg:loop}, the agent profiles a parent
candidate and uses the diagnosis to choose one component to edit.
If it chooses the schedule, it can edit a worker queue directly or
search over scheduling costs (\S\ref{sec:tools-search}). Prior trials
and a library of skills for building, diagnosing, and optimizing
megakernels guide these decisions.

\begin{algorithm}[!htb]
\caption{Megakernel optimization loop}
\label{alg:loop}
\footnotesize
\begin{algorithmic}[1]
\REQUIRE Validated initial candidate $a_0$, reference outputs, operating
points $\mathcal{P}$, skill library $\mathcal{L}$, budget $B$
\STATE Measure $a_0$ over $\mathcal{P}$ and initialize $\mathcal{A}\gets\{a_0\}$
\WHILE{budget $B$ remains}
  \STATE Select $a=(G,O,S)$ from $\mathcal{A}$ using prior trials and $\mathcal{L}$
  \STATE Profile $a$ and locate the tasks involved in a stall
  \STATE Choose $X\in\{G,O,S\}$ from the diagnosis and $\mathcal{L}$
  \STATE Build $a'$ by editing $X$
  \IF{$X=G$}
    \STATE Adapt the handlers and build queues for the new graph
  \ENDIF
  \IF{the queues or reference-output checks fail}
    \STATE Record the failed trial and \textbf{continue}
  \ENDIF
  \STATE Measure $L_s(a')$ for each $s\in\mathcal{P}$ with tracing off
  \IF{$R(a'\mid a)<1$ in Eq.~\eqref{eq:objective}}
    \STATE Retest $a'$ against $a$ in paired runs
  \ENDIF
  \STATE Record the edit, evidence, and timings; update $\mathcal{L}$
  \STATE Retain confirmed gains and diverse valid candidates in $\mathcal{A}$
\ENDWHILE
\RETURN The best confirmed candidate $a^*$, trial records, and $\mathcal{L}$
\end{algorithmic}
\end{algorithm}

\para{Search objective.} The agent starts from an existing
megakernel or builds one from the reference computation using the
template. It records the initial graph, operator code, queues, and
reference outputs. For decoding, a candidate uses one binary and one
queue plan across all context lengths in the target set $\mathcal{P}$.
Let $L_s(a)$ be the median GPU decode-step latency of candidate $a$ at
context length $s$. Given a comparison kernel $b$, the search minimizes
the geometric mean of the per-context latency ratios,
\begin{equation}
 R(a\mid b)=\left(\prod_{s\in\mathcal{P}}
 \frac{L_s(a)}{L_s(b)}\right)^{1/|\mathcal{P}|}.
 \label{eq:objective}
\end{equation}

A score below one favors the candidate. An edit is compared with its
parent, and candidates ranked together use a common baseline. Each
context length receives equal weight in the log ratio.
For a stateful decode step, the comparison uses the same input token
and restores the same prefix state before each replay. This keeps the
amount of attention work fixed within each pair of measurements.

\para{Choosing an edit.} The agent inspects the current candidate at
a particular context length. Each proposal cites an interval from the
modeled SM timeline and a hardware counter measured over the full decode
step for that plan and context. These observations guide further
inspection. For example, if several queues wait for one producer, the
agent checks when its inputs became available and when it actually
executed. A delay in the producer's queue motivates a schedule edit.
A long interval within the producer between loading its inputs and
publishing its first output motivates examining its code or its task
boundaries.

The proposal states what should change if the diagnosis is correct.
For example, advancing a ready producer should shorten the
time its consumers spend waiting for its output. Several queue
placements can test that hypothesis. The agent records those placements
under one proposal so that later rounds can recover both the best plan
and the alternatives already tried.

\para{Candidate selection.} The agent checks queue coverage and
dependencies before running a candidate. For decoding, it checks that
the logits are finite and compares them with reference logits using
cosine similarity and numerical error. It measures latency with tracing
disabled and independently retests promising edits against their parent,
alternating the two implementations after warmup. The record links each
edit to its parent, evidence, correctness checks, and per-context timings.
An incorrect state write can affect a later token even when the current
logits match the reference. For Qwen3.5-4B, we replayed a step from
the same prefix and compared the updated convolution and recurrent
states. We then decoded consecutive tokens so that each step consumed
the state left by its predecessor.

Keeping the parent lets the agent test different explanations on the
same implementation. In the Qwen3.5-4B search
(\S\ref{sec:eval-breakdown}), the agent fused a projection with the causal
convolution that followed it. The agent tested two alternatives on this graph.
One changed how an operator used the cache. The other reordered producer
and consumer tasks while keeping the operators fixed.
In paired tests, the cache edit reduced latency at three of four context
lengths. It saved $41\us$ at length 16 and added $8\us$ at length 8192.
The queue edit did not reduce latency at any length. Across all four
lengths, the cache edit scored $0.9952$ relative to the fused kernel
under Eq.~\eqref{eq:objective}. The agent used this version for its next
operator trial.
When the search budget is exhausted, the agent returns the best validated
candidate and its executable queues.

\section{Megakernel Optimization Harness}
\label{sec:tools}

The \sys{} harness provides an editable megakernel template and tools for
estimating SM idle time, tracing stalls, and searching over worker queues.
Shared task identifiers link the execution trace to the graph and queues.
When a task stalls, the agent can trace the wait to its producer, revise
the producer's code or queue placement, check the resulting plan, and
measure decode latency on the target GPU with tracing disabled.

\subsection{Megakernel Template}
\label{sec:tools-template}

The template extends the persistent interpreter of Hazy
Research~\citep{hazy}. Each resident worker executes a queue of integer
instructions supplied at launch. The runtime dispatches each instruction,
manages shared-memory pages, and provides primitives for waiting on and
publishing data across workers. The model implementation supplies the
numerical handlers, the placement of data in those pages, and the points
at which other tasks may consume an output. This interface lets the agent
modify an operator without reimplementing the worker protocol.

In the default template, a controller prepares the next instruction while
other warps execute the current one. One loader can fetch inputs such as
weights ahead of time. A second loader waits for activations produced in
the current step. Consumer warps perform the arithmetic, and a storer
writes and publishes the result. The agent can change the code for the
role implicated by a trace.

The two instruction slots share a pool of physical pages. Once all users
of a page signal its release, the next instruction can reuse it while
other pages still hold live data. Given the useful bytes on each page
in a pipeline phase, a tool reports how much of the pool that layout
occupies. In the Qwen3.5-4B kernel, the loader stages the next set of
projection rows in one group of shared-memory pages while consumer
warps reduce rows from another.

The queue checker verifies that every task appears exactly once. It adds
an edge between consecutive tasks on each worker and checks the combined
graph of data dependencies and queue order for cycles. This catches
plans in which two workers would wait on each other even though the
original task graph was acyclic. Suppose each of two queues starts with
a consumer followed by the producer that the other consumer needs. Both
workers will wait at the head of their queues. The checker returns the
cycle, distinguishes data dependencies from queue-order constraints, and
reports the worker and positions for each queue edge. The agent can then
revise the implicated queue before launching the kernel. A valid plan
is packed into the instruction queues consumed by the compiled kernel.

\subsection{SM Idle-Time Estimation}
\label{sec:tools-idle}

For a fixed graph, plan, and context length, the estimator models each
task's duration from its logical global-memory traffic, assuming an equal
share of device bandwidth per worker. For task $v$, let $q_v$ be the
modeled finish time of the preceding task in its queue and $r_v$ the
latest modeled finish time among its producers. Each is zero if the
corresponding predecessor is absent. The modeled start time and the
time the worker spends waiting for inputs are
\begin{equation}
 \hat{t}_{\mathrm{start}}(v)=\max(q_v,r_v), \qquad d_v=\max(0,r_v-q_v).
 \label{eq:task-wait}
\end{equation}
When $d_v>0$, the estimator attributes the wait to the producer that
finishes at $r_v$ and sums these waits across its consumers.

For worker $w$, let $D_w$ be the sum of $d_v$ over its queue and $F_w$
the time from its last task's completion to the end of the step. For
$W$ workers and modeled step duration $T$, the estimated idle fraction is
\begin{equation}
 \frac{\sum_{w=1}^{W}(D_w+F_w)}{W T}.
 \label{eq:idle}
\end{equation}
Short waits on several workers can give one producer a larger share of
total idle time than a long wait on a single worker. The agent can inspect
that producer's queue position and warp trace before testing an earlier
placement. The trace shows how prefetch and overlapping warp roles affect
the wait on the GPU. Long idle periods after most queues finish instead
suggest examining how the remaining tasks are partitioned.

\subsection{Profiling and Stall Localization}
\label{sec:tools-profile}

The profiler pairs device measurements with events recorded by the
template. Nsight Compute reports counters for a full decode step,
including DRAM traffic and achieved bandwidth. Bandwidth samples from a
profiled execution can identify a shorter interval of interest. To
attribute that interval to a task, the profiler aligns samples and
warp-role timestamps from the same invocation and looks up each task's
worker, queue predecessor, and data producers. Two instances of the same
operator can occupy different positions in their respective queues.
The task identifier singles out the instance whose loader or consumer
was waiting during the sampled interval. To align the two clocks, the
profiler bounds the offset by requiring the full span of software events
to fit within the hardware kernel interval. It uses that bound and the
spacing of the bandwidth samples to identify which task events could
overlap a low-bandwidth interval.

For example, a consumer can have a long wait even when the producer
published its output promptly. The trace allows the agent to compare the
publication time with the release of the shared page the consumer needs.
If the previous instruction still owns that page, the agent can test a
change to when the operator releases it. If the page was available and
publication was late, it can instead examine the producer and its queue.
The resulting proposal records the specific events that motivated the
edit.

\subsection{Cost-Model Search}
\label{sec:tools-search}

The agent can propose queues directly or generate them from scheduling
costs. In the byte-based model, let $b_s(v)$ denote the logical bytes
accessed by task $v$ at context length $s$. Its scheduling cost is
\begin{equation}
 c_\theta(v)=\frac{\theta_v}{|\mathcal{P}|}\sum_{s\in\mathcal{P}} b_s(v),
 \label{eq:byte-cost}
\end{equation}
where $\mathcal{P}$ is the set of target context lengths and $\theta_v$
is the coefficient for $v$'s operator, with optional layer-specific
overrides. Given a cost table $c$, such as $c_\theta$, the queue builder
computes the largest total cost on a path from $v$ to a sink,
\begin{equation}
 BL(v)=c(v)+\max_{u\in\mathrm{children}(v)}BL(u),
 \label{eq:bl}
\end{equation}
where the maximum is zero at a sink. As in HEFT's upward
rank~\citep{heft}, the longest remaining path sets priority, here using
only task costs. Once all predecessors are assigned, a task is eligible.
The builder appends the eligible task with largest $BL$ to the
least-loaded worker, breaking ties by identifier. A cost change can
therefore alter both task order and worker assignment.

\begin{figure*}[!t]
\centering
\includegraphics[width=\textwidth]{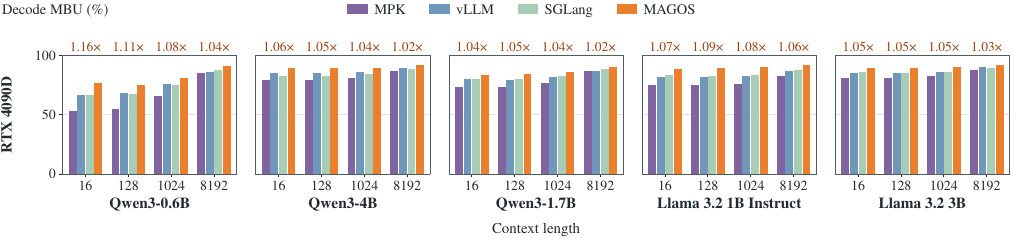}\par
\vspace{3pt}
\includegraphics[width=\textwidth]{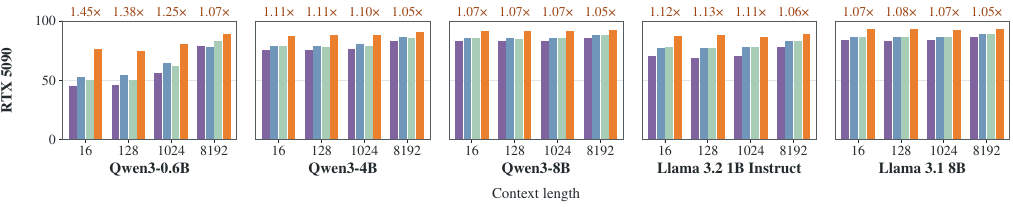}
\caption{Decode memory bandwidth utilization (MBU) at batch size~8 across
models and context lengths on the RTX~4090D (top) and RTX~5090 (bottom).
Labels give \sys{}'s speedup over the faster of vLLM and SGLang.}
\label{fig:decode-models}
\end{figure*}

The tool measures the current queues first. It then generates queues
from discrete cost settings, checks each plan, and benchmarks each
distinct set of queues with the same binary. Two settings that produce
identical queues share a measurement. GPU latency determines which plan
the agent retains.

After a graph edit splits a projection tile, the tool can retain the
operator's coefficient in Eq.~\eqref{eq:byte-cost} and recompute the cost
of each smaller task from its own byte count. The agent can then compare
the resulting plan with round-robin placement on the new graph.

\section{Experiments}
\label{sec:eval}

How does \sys{} compare with vLLM~\citep{vllm}, SGLang~\citep{sglang},
and MPK~\citep{mpk} across GPUs, models, and context lengths at batch
size~8 (\S\ref{sec:eval-e2e})? How does this comparison vary with batch
size and context length on Qwen3.8-27B (\S\ref{sec:eval-batch})? Which
edits improve a common starting megakernel (\S\ref{sec:eval-breakdown})?

We varied the attention backend (FlashInfer~\citep{flashinfer},
FlashAttention~\citep{flashattention}, or Triton-based
kernels~\citep{triton}), compilation, and CUDA Graph replay. For each
GPU, model, and batch size, we used each engine's fastest tested
configuration across the four context lengths.

\subsection{Decoding Across Models}
\label{sec:eval-e2e}

We measure GPU latency for one decode step, from a fixed input state to
the logits for the full batch. For comparison across models, we report
logical memory bandwidth utilization (MBU)~\citep{databricks_mbu,forge},
\begin{equation}
 \mathrm{MBU}_s(a)=\frac{B_s}{L_s(a)\,\mathit{BW}},
 \label{eq:mbu}
\end{equation}
where $B_s$ is the logical byte count for the workload at context length
$s$, $L_s(a)$ is the measured step latency, and $\mathit{BW}$ is the
nominal device bandwidth. All four systems use the same $B_s$ at each
operating point. Figure~\ref{fig:decode-models} compares five models
per GPU at batch size~8 and context lengths of 16, 128, 1024, and 8192.
Across these 40 operating points, \sys{} reaches 74.7--93.2\% MBU,
with absolute gains of 1.9\%--23.6\% over the faster of vLLM and SGLang.
MPK used one compiled graph per model across the four lengths.
Over all 20 configurations per GPU, the measured decode-step latencies
give \sys{} a geometric mean speedup over MPK of $1.15\times$ on the
RTX~4090D and $1.20\times$ on the RTX~5090.

Qwen3-0.6B shows the largest absolute MBU gains over the faster serving
engine at length 16, reaching 10.7\% on the RTX~4090D and 23.6\% on the RTX~5090.
On the RTX~5090, \sys{} reaches 76.5\% MBU versus 52.9\% for vLLM
($1.45\times$ speedup). At 8192 the gaps narrow to 3.1\% and 6.0\%,
respectively. All ten GPU--model pairs reach their highest \sys{} MBU at
8192, though Llama~3.1~8B stays within 92.7--93.2\% across all lengths.

For the three models tested on both GPUs, the speedup over the faster
serving engine was larger on the RTX~5090 at every matched context length.
Across these 12 workloads, the geometric mean speedup was $1.07\times$
on the RTX~4090D and $1.16\times$ on the RTX~5090.

\subsection{Effect of Batch Size}
\label{sec:eval-batch}

\begin{figure*}[!t]
\centering
\includegraphics[width=\textwidth]{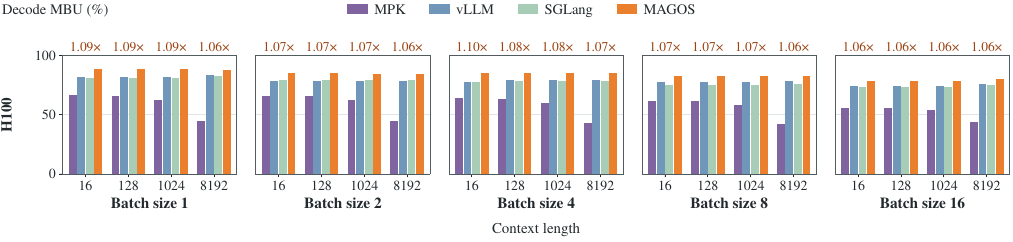}
\caption{Decode MBU for Qwen3.8-27B on the H100 across five batch sizes.
Each panel fixes the batch size. Labels give \sys{}'s speedup over the
faster of vLLM and SGLang.}
\label{fig:decode-batch}
\end{figure*}

Figure~\ref{fig:decode-batch} compares Qwen3.8-27B on the H100 at batch
sizes 1, 2, 4, 8, and 16.
\sys{} exceeds the faster of vLLM and SGLang by 4.2\%--7.5\% in
absolute MBU across all 20 operating points. At batch size~8, MBU is
82.6--82.7\% for \sys{}, 77.4--78.3\% for vLLM, and 75.3--76.2\% for
SGLang. MPK reached 42.49\%--66.81\% MBU across all batch sizes.
Over the 20 combinations of batch size and context length, the measured
decode-step latencies give \sys{} a geometric mean speedup of $1.49\times$
over MPK.

At every length, \sys{} MBU peaks at batch size~1 (88.1--88.7\%) and
is lowest at size~16 (78.5--80.5\%). The absolute drop ranges from
7.6\% at length 8192 to 10.1\% at lengths 16 and 128. MBU rises
slightly from batch size~2 to~4, by 0.5\%--1.2\%.
At length 8192, increasing the batch size from 1 to 16 raised \sys{}'s
decode-step latency from 17.54 to 22.17\,ms. Each step produces one token
per request, so aggregate GPU decode throughput rose from 57 to 722
tokens/s.

\subsection{Ablation Study}
\label{sec:eval-breakdown}

We ran seven independent searches for Qwen3.5-4B on one RTX~5090 at
batch size~1, one for each nonempty subset of graph ($G$), operator
($O$), and schedule ($S$) edits. All searches started from the same
dense BF16 megakernel with 84,456 tasks assigned round-robin (RR) to
170 worker queues. A graph edit could adapt the handlers needed for
its new task partition. When schedule edits were disabled, each new
graph used RR. We count the common baseline as round~1. Each search
then evaluated 29 proposals, with one additional proposal for $G{+}O$.
Each selected implementation used one queue plan across all four context
lengths. We checked its logits
against the same reference and timed a fixed-position GPU decode step
with tracing disabled, excluding prefill and state restoration.

\begin{figure*}[!t]
\centering
\includegraphics[width=\textwidth]{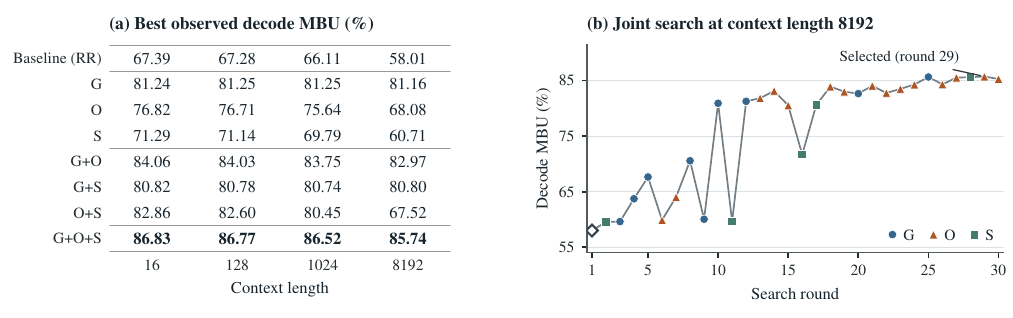}
\caption{Decode MBU for Qwen3.5-4B on the RTX~5090 at batch size~1.
(a) Round-robin (RR) baseline and highest recorded MBU for each set of
allowed edits at each context length. Bold marks the highest value in each
column. (b) Candidate MBU by round of the joint search at context length
8192. The open diamond marks the baseline. Other symbols identify graph
($G$), operator ($O$), and schedule ($S$) edits.}
\label{fig:ablation}
\end{figure*}

\begin{figure*}[!t]
\centering
\includegraphics[width=\textwidth]{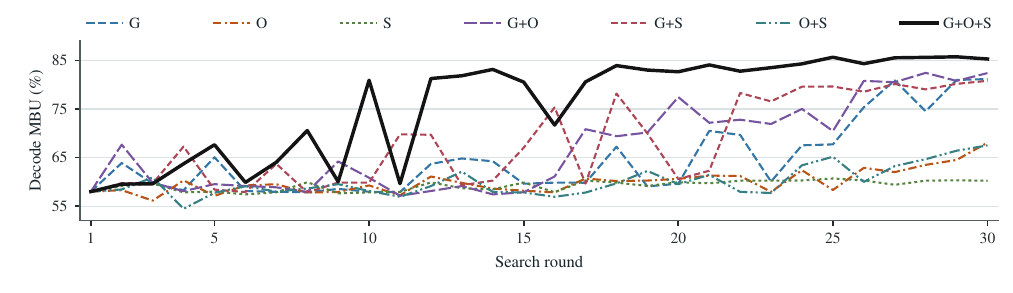}
\caption{Candidate MBU by search round for Qwen3.5-4B at context length
8192 on the RTX~5090 (batch size~1). All curves start from the round-robin
baseline in round~1. The solid line shows the joint search over graph,
operator, and schedule edits. Dashed lines show searches restricted to the
edit sets in the legend.}
\label{fig:ablation-trajectories}
\end{figure*}

At context length 8192, the benefit of editing the graph depended on how
the resulting tasks were implemented. With the original reduction, splitting
each KV head's history into 32 partitions instead of four cut latency by
0.773\,ms at 8192 but added 0.423\,ms at 16. In round~10, the joint search
changed both task partitioning and projection tile size, reaching
80.92\% MBU at context length 8192. Round~11 tested a schedule on an
earlier graph and reached 59.64\%. The agent then returned to the
round~10 graph and reached 81.27\% in round~12
(Figure~\ref{fig:ablation}b).

Across the first 30 rounds, the joint search peaked at 85.74\% MBU at
8192, compared with 82.43\% for $G{+}O$, the strongest restricted
trajectory shown (Figure~\ref{fig:ablation-trajectories}). The additional
$G{+}O$ proposal reached 82.97\% (Figure~\ref{fig:ablation}a).
The joint search reached its peak when a round~29 operator edit
parallelized the reduction across the 32 history partitions. It tested
five schedule edits and ultimately retained RR on the revised graph of
48,432 tasks. The graph-only search peaked in round~30 at all four
lengths, ranging from 81.16\% to 81.25\% MBU (Figure~\ref{fig:ablation}a).

We also retimed each search's selected implementation across all four
contexts. At 8192, the selected single-component implementations reached
81.04\% MBU with $G$, 68.05\% with $O$, and 60.72\% with $S$.
The joint implementation reached 85.77\%, ahead of all six restricted
implementations, with $G{+}O$ closest at 82.97\%. The ranking of the
restricted searches depends on context length. At length 16, $O{+}S$
on the original graph reached 82.84\% MBU, ahead of $G$ at 81.12\%.
At 8192, $O{+}S$ fell to 67.55\%, while $G$ sustained 81.04\% with
round-robin queues on its revised graph.

For the joint search, we timed the finalists against the starting
kernel in two independent runs with opposite timing orders. Each
finalist had to beat the starting kernel at every length in both runs.
We selected the lowest geometric mean of the two scores from
Eq.~\eqref{eq:objective}. In a separate paired retest, the selected
kernel achieved speedups of $1.291\times$, $1.293\times$, $1.313\times$,
and $1.483\times$ at lengths 16, 128, 1024, and 8192, respectively.
The largest reduction was from 8.371 to 5.646\,ms at 8192. The geometric
mean speedup across the four lengths was $1.343\times$.

\section{Conclusion}
\label{sec:conclusion}

We presented \sys{}, an autonomous agent that jointly optimizes a
megakernel's task graph, operator implementations, and worker schedule.
Its harness links an editable template to an SM idle-time estimator and
a warp-level profiler through shared task identifiers. The agent can
trace a waiting consumer to its producer, inspect the code that publishes
the data, and use cost-model search to test alternative queues on the
same binary. As graph or operator edits change when data become ready,
the agent can revisit task placement and measure the combined effect
of these decisions on the full decode step. Across
three GPU architectures, \sys{} sped up decoding by $1.02\times$--$1.45\times$
over the faster of tuned vLLM and SGLang and by $1.15\times$--$1.49\times$
over MPK (per-GPU geometric means).

\clearpage
\bibliography{references}
\bibliographystyle{icml2026}

\end{document}